\documentclass{jaa}
\usepackage{natbib}
\usepackage{longtable}
\usepackage{multirow}
\usepackage[dvipsnames]{xcolor}
\usepackage[normalem]{ulem}
\usepackage{xcolor} 

\usepackage{graphicx}

\begin{document}\sloppy

\title{Comparative Analysis of Solar Granulation Across Magnetic Regions}


\author{Ananthapadmanabhan K K
\textsuperscript{1} and Nitin Yadav\textsuperscript{2,*}}
\affilOne{\textsuperscript{1}School of Physics, Indian Institute of Science Education and Research Thiruvananthapuram, Thiruvananthapuram 695551, Kerala, India.\\}
\affilTwo{\textsuperscript{2}Department of Physics, Indian Institute of Technology Delhi, Delhi 110016, India.}


\twocolumn[{

\maketitle

\corres{nitnyadv@gmail.com}

\msinfo{1 January 2015}{1 January 2015}

\begin{abstract}
Solar granulation, the surface manifestation of near-surface convection, is central to linking the solar interior and atmosphere. We present a comparative study of photospheric granulation in Quiet Sun, Weak Plage, and Strong Plage regions using high-resolution radiative magnetohydrodynamic simulations. Granules are identified as coherent upflows at optical depth unity, enabling consistent comparisons across magnetic environments. We analyze granule sizes, shapes, thermodynamic and kinematic properties, fractal scaling, vorticity, and acoustic energy flux. Our results show that the characteristic granulation scale ($\sim$1–1.5 Mm) is insensitive to magnetic field strength, set primarily by radiative cooling and stratification. Magnetic fields modulate convection by suppressing horizontal expansion, shifting surface area from large to small granules, reducing contrasts, and narrowing thermodynamic ranges. Turbulent scaling remains universal, with invariant fractal dimensions and perimeter–area relations, though fragmentation occurs at smaller scales in stronger fields. Magnetized regions exhibit enhanced intergranular vorticity and acoustic energy flux, indicating more efficient wave generation. These findings reveal that magnetic fields reorganize granulation, channeling convective energy into stabilized, acoustically active structures that strengthen the photosphere–atmosphere coupling.
\end{abstract}


}]


\doinum{12.3456/s78910-011-012-3}
\artcitid{\#\#\#\#}
\volnum{000}
\year{0000}
\pgrange{1--}
\setcounter{page}{1}
\lp{1}


\section{Introduction}

Solar granulation is the most immediate manifestation of convection on the visible surface of the Sun \citep{Stein1998, Nordlund2009}. 
Convection shapes the layered structure of the photosphere where most visible light originates, and contributes to the energy balance of the dramatic activity in the chromosphere and corona \citep{cherry2025}.
Granulation appears as a dynamic cellular pattern of bright granules and dark intergranular lanes, reflecting the continuous overturning of plasma in the uppermost layers of the convection zone. In these cells, hot plasma rises from subsurface layers, radiatively cools as it approaches the photosphere, and subsequently descends along the cooler, darker intergranular lanes. This cycle gives the photosphere its characteristic mottled appearance \citep{Title1989, Hirzberger1997}. 
 
The driving mechanism behind solar granulation originates in the very thin radiative boundary layer near the surface, where efficient cooling produces low-entropy plasma. This cooling causes the gas to become denser than its surroundings, creating narrow, fast downdrafts that extend deep into the convection zone \citep{Stein1989}. Because most of the buoyancy work occurs in this surface layer, solar convection is highly nonlocal: energy extracted at the surface drives motions throughout the upper convection zone \citep{Nordlund2009}. Radiative cooling also triggers hydrogen recombination, releasing ionization energy that escapes as radiation, further enhancing density contrasts and accelerating the descent of cool plasma. Thus, granulation is primarily a surface-driven phenomenon, powered by radiative losses rather than by heating from below \citep{Spruit1990, rast1999}.

Mass conservation in a strongly stratified atmosphere controls the overall topology of the convective flow. As hot plasma rises into regions of lower density, it expands horizontally, forcing most of the mass to turn over within approximately one pressure scale height \citep{Spruit1990}. Consequently, ascending flows are broad, slow, and nearly isentropic, while descending flows are narrow, fast, and entropy-deficient. This asymmetry between upflows and downflows defines the granular pattern observed at the surface. The scale height near the photosphere, approximately 300~km, sets the vertical extent of granules, while the horizontal scale is determined by the distance over which the rising plasma can efficiently radiate energy before cooling and sinking again, yielding characteristic cell sizes near 1~Mm \citep{Nelson1978,Nordlund1978}.


In the QS, where magnetic fields are weak, solar granulation is driven primarily by radiative surface cooling and displays a well-defined characteristic scale, reflecting the turnover timescale of convective cells. As magnetic flux density increases, however, the morphology and dynamics of granules diverge from this hydrodynamic regime \citep{Voegler2005, Danilovic2008}. In plage regions, magnetic flux tubes concentrated in intergranular lanes exert magnetic pressure that restricts the horizontal expansion of rising plasma, leading to statistically smaller granules \citep{Topka1992, Buehler2015}. While the deep thermal structure of plage granules remains broadly similar to that of the QS, the changing force balance causes magnetic energy to become comparable to or greater than the kinetic energy of the flows. These magnetic forces suppress horizontal motions and reduces convective efficiency, giving rise to smaller, shorter-lived, and lower-contrast granules typical of active regions \citep{Nordlund2009,Danilovic2010, Kobel2014}.

Recent long-term analyses using continuous, high-cadence observations from the \textit{Helioseismic and Magnetic Imager} (HMI) aboard \textit{SDO} have shown that solar granulation exhibits measurable variations over the 11-year solar cycle, indicating that the Sun's global magnetic activity modulates the statistical properties of convective cells. \citet{Ballot2021, Title1989} reported an increase of about 2\% in global granule density (Mm$^{-2}$) during periods of high solar activity, accompanied by a comparable 2\% decrease in mean granule area. This corresponds to a higher number of smaller granules at solar maximum. Notably, these variations persist even after masking magnetic structures stronger than 30~G, suggesting that the modulation extends into inter-network regions, where weak, large-scale magnetic fields remain dynamically coupled to convective motions \citep{Ballot2021, Kobel2014}. This implies that magneto-convective interactions operate across all spatial scales, not just within localized flux concentrations \citep{Danilovic2010}. Despite these geometric changes, the overall filling factor, defined as the product of granule density and mean area, remains approximately constant over the solar cycle \citep{Ballot2021}. 

Convective motions at the solar surface act as powerful drivers of a variety of dynamical processes \citep{Stein1998,Nordlund2009}. They stochastically excite the acoustic p-mode oscillations that helioseismology relies on to investigate the structure and dynamics of the solar interior. The interaction between granular convection and the magnetic field also drives a variety of dynamic phenomena in the upper solar atmosphere. Granular buffeting, magnetic flux emergence, and the continual stressing of magnetic field lines have been proposed as plausible mechanisms for generating spicules, dynamic fibrils, and other jet-like structures, as well as small-scale reconnection-driven flows in the chromosphere and transition region \citep{DePontieu2004,DePontieu2007,Hansteen2006,Sykora2017}.

High-resolution H$\alpha$ observations have directly linked such spicular activity to photospheric convective forcing, showing that the type II spicules ubiquitous in the quiet Sun and coronal holes are preferentially excited where granular flows and magnetic flux interact at the network boundary \citep{Samanta2019}. Similarly, small-scale magnetic reconnection events at the base of the chromosphere, so-called quiet-Sun Ellerman bombs, occur ubiquitously across the granulation pattern and are estimated to number in the hundreds of thousands on the Sun at any given time, underscoring how pervasively granular-scale magnetic dynamics feed reconnection-driven activity in the low atmosphere \citep{Joshi2020,JoshiRouppe2022}.

These same turbulent flows also generate a broad spectrum of magnetohydrodynamic (MHD) waves, which transport energy upward into the chromosphere and contribute to its heating \citep{jess2009,Cranmer2005}. For example, granular buffeting motion could be responsible for the excitation of vortices and associated Alfv\'en waves \citep{2020ApJ...894L..17Y,kannan2024}. In addition, convection continually displaces and twists the footpoints of magnetic flux tubes rooted in the photosphere \citep{fedun2011,Wedemeyer2012}, and exploding granules in particular have been identified as sites of mesogranular-scale magnetic flux emergence that intensifies within the surrounding intergranular lanes, providing localized triggers for chromospheric activity above the granulation pattern \citep{Palacios2012,Guglielmino2020}. This motion launches further MHD waves and can induce magnetic stressing and reconnection in the overlying coronal field, providing an important pathway for releasing energy that heats the corona \citep{DePontieu2007}.

Observational studies of solar granulation are inherently limited by projection effects, finite spatial resolution, and the opacity of the solar atmosphere, which restrict measurements to a two-dimensional surface layer \citep{Title1989, Hirzberger1997}. Moreover, disentangling the complex, nonlinear relationship between magnetic flux density and convective efficiency in transitional regimes, such as those between the QS and plage, remains challenging. Radiative magnetohydrodynamic (MHD) simulations provide a powerful complementary approach to overcome these limitations \citep{2020ApJ...894L..17Y,2021A&A...652A..43Y, 2021A&A...645A...3Y}. By resolving the full three-dimensional stratification of the solar photosphere, these simulations enable controlled experiments that isolate specific magnetic environments and quantify how granular geometry and dynamics scale with magnetic flux density, free from atmospheric seeing and line-of-sight ambiguities. In this study, we employ high-resolution MHD simulations to perform a comparative analysis of solar granulation across three representative magnetic regimes: Quiet Sun (QS), Weak Plage (WP), and Strong Plage (SP).

In Section 2, we describe the numerical setup employed for our MHD simulations and provide details of simulation data used in our analysis. Section 3 outlines the methodologies applied for data processing and analysis. In Section 4, we present the results and provide a detailed interpretation. Finally, Section 5 summarizes the key findings and provides concluding remarks.




\begin{figure*}[h]
    \centering\includegraphics[width=0.9\textwidth]{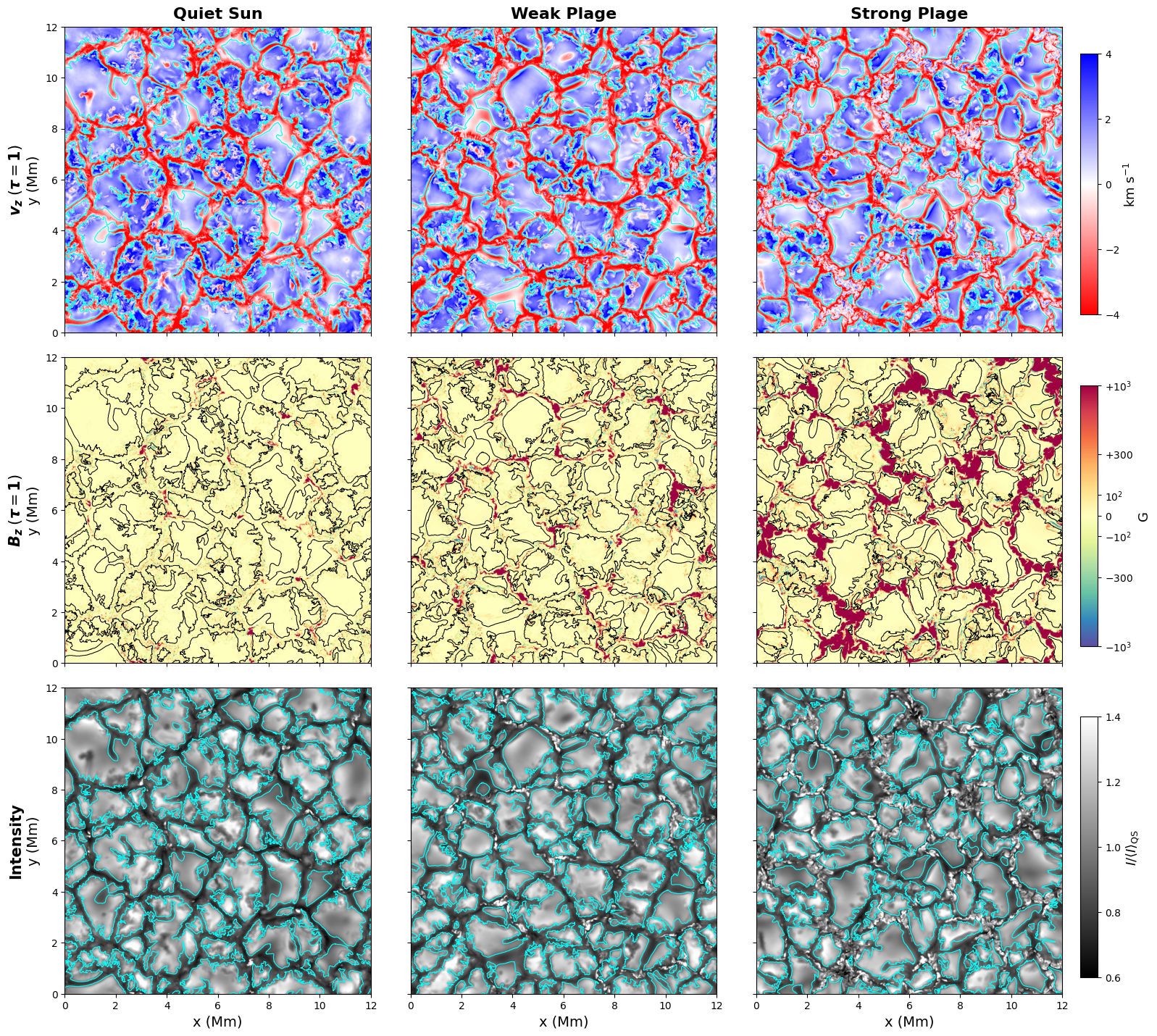}
    \caption{Comparison of photospheric granulation in quiet-Sun (QS), weak-plage (WP), and strong-plage (SP) regions. Top row: Vertical velocity, $v_z$, at optical depth $\tau=1$, with cyan contours outlining individual granules. Middle row: Vertical magnetic field, $B_z$, at $\tau=1$, with black granule contours; the colour bar uses a symmetric logarithmic scale, with the $\pm 300$ G levels marked. Bottom row: Continuum intensity normalized to the mean quiet-Sun intensity, $I/\langle I\rangle_{\rm QS}$, using a common intensity scale across all three regions, with cyan granule contours.}
    \label{fig:multi_panels}
\end{figure*}

\begin{figure*}[h]
    \centering
    \includegraphics[width=0.95\textwidth]{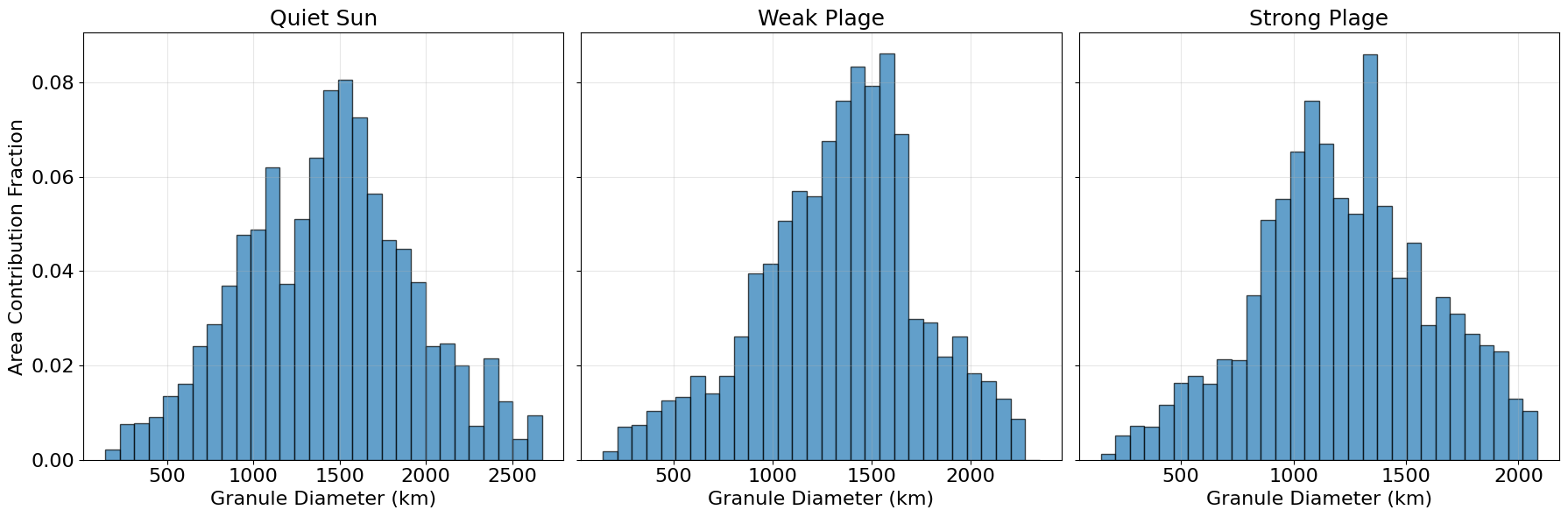}
    \caption{Fractional area contribution of granules as a function of diameter for QS, WP, and SP regions. Each bar shows the fraction of the total granular area contained within a given diameter bin.}
    \label{fig:area_contribution}
\end{figure*}


\begin{figure*}[h]
    \centering
    \includegraphics[width=0.95\textwidth]{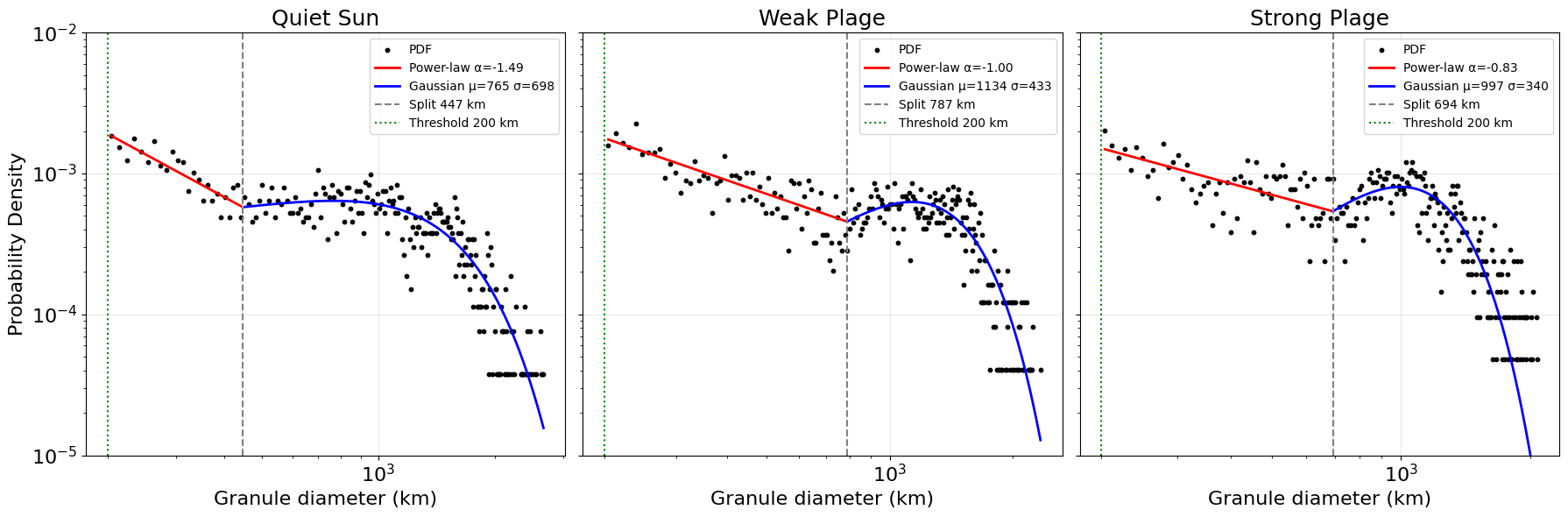}
    \caption{Granule size distributions in QS, WP, and SP regions. PDFs of granule diameters are shown with small granules fitted by a power-law (red) and large granules by a Gaussian (blue). The dashed line indicates the automatic split, and the dotted green line marks the 200 km diameter threshold. Fitted parameters $\alpha$ (power-law), $\mu$ and $\sigma$ (Gaussian) are shown in the legend.}
    \label{fig:pdf_vs_r}
\end{figure*}


\begin{figure*}[h]
    \centering
    \includegraphics[width=0.95\textwidth]{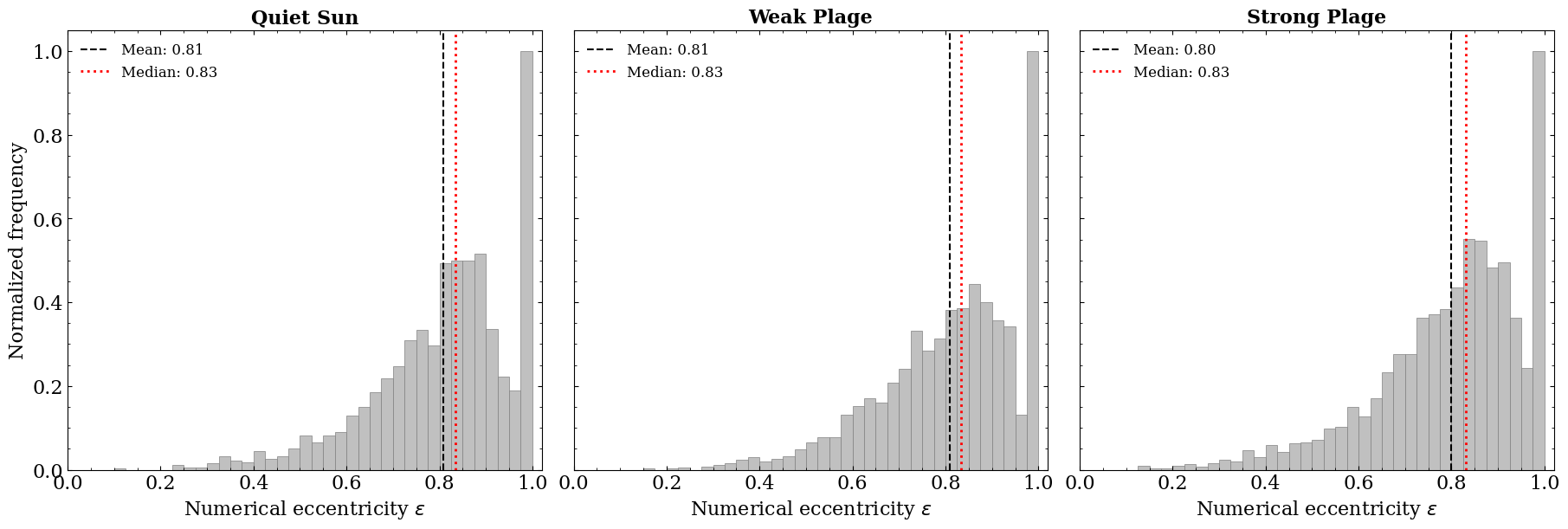}
    \caption{Distribution of granule eccentricities in different solar regions. Normalized histograms of numerical eccentricity ($\epsilon$) are shown for QS, WP, and SP regions. Mean (dashed black line) and median (dotted red line) values are indicated for each region.}
    \label{fig:ecce}
\end{figure*}

\begin{figure*}[h]
    \centering
    \includegraphics[width=0.95\textwidth]{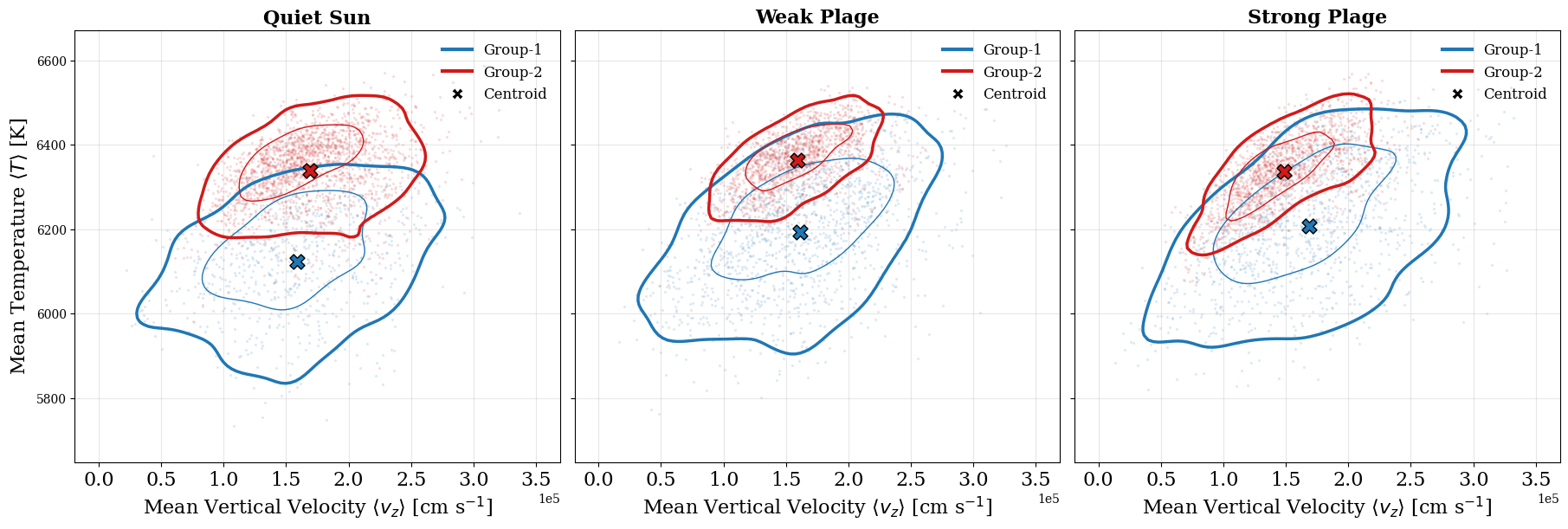}
    \caption{Mean vertical velocity versus mean temperature over granules is shown for QS, WP, and SP regions. Granules are divided into small (blue) and large (red) groups using region-specific diameter cutoffs. Contours indicate 50\% and 90\% density levels, and X markers denote group centroids.}
    \label{fig:vz_T}
\end{figure*}

\section{Data and Numerical Setup}

We use the 3D radiative MHD code MURaM to simulate different solar regions: QS, WP, and SP. MURaM solves the MHD equations for a compressible plasma, in a Cartesian box, employing a box-in-a-star setup to capture dynamics and energy transport in the upper convection zone and lower solar atmosphere \citep{Vogler2005, Rempel_2014}.

An initial hydrodynamic run of 2 h was followed by an MHD run of 1.2 h to allow the system to evolve toward a statistically stationary state \citep{2015A&A...581A..42B} . Simulations were performed with mean vertical magnetic fields of 10, 50, and 200 G, representing QS, WP, and SP, respectively.

The simulation domain spans 12 Mm × 12 Mm × 4 Mm (x, y, z) with a 10 km grid spacing, with the lower boundary 1.5 Mm below the mean surface and the top boundary 2.5 Mm above the mean surface. Periodic boundary conditions are applied in the horizontal directions. The lower boundary permits plasma inflows and outflows, with the entropy of the inflowing material held constant, while the upper boundary is closed to vertical plasma flows \citep{kannan2024}. The magnetic field is vertical at the upper and lower boundaries. For analysis, we focus on near-surface layers, minimizing boundary effects. We have used a 10-minute time series with a $\sim$ 20 s cadence for the analysis.

Given the characteristic granulation scale of approximately $1$--$1.5\,\mathrm{Mm}$, the $12\times12\,\mathrm{Mm}^2$ computational domain contains several tens of granules in each snapshot. Aggregating all snapshots therefore yields several thousand granule detections for each magnetic regime, providing a statistically robust sample for the distribution of granule properties. Although individual granules may persist across multiple snapshots, their morphology and dynamical properties evolve continuously on comparable timescales. Consequently, each snapshot samples a different instantaneous realization of the photospheric granulation pattern, making the aggregated dataset well suited for statistical characterization of granule morphology and dynamics.
\section{Analysis}



\subsection{Granule Selection}

\subsubsection{Definition and Identification of Granules}

We define a granule as a coherent region of convective upflow located at the optical depth unity surface (\(\tau_{500} = 1\)). This layer corresponds to the visible photosphere, where most photons escape.
At this height, the vertical velocity field (\(v_z\)) serves as a reliable proxy for convective motion: bright granules are associated with hot, ascending plasma (\(v_z > 0\)), while dark intergranular lanes correspond to cooler, descending plasma (\(v_z < 0\)). This physically grounded definition links the observed brightness structure of the photosphere directly to the underlying hydrodynamic flow field.

Granule detection was performed using the vertical velocity field extracted from each simulation snapshot at \(\tau_{500} = 1\). Regions of positive vertical velocity (\(v_z > 0\)) were initially identified as candidate granules.

The intergranular lanes are occupied by compact kilogauss magnetic concentrations. Between the three magnetic regimes, the principal difference is the filling factor and spatial pervasiveness of these concentrations, i.e., the fraction of the intergranular lane network occupied by such strong magnetic fields, with the weak and strong plage simulations exhibiting a more spatially pervasive population of magnetic bright points and associated magnetic upflow features than the quiet-Sun simulation. In contrast, the vertical magnetic field within granule interiors is typically one to two orders of magnitude weaker (generally a few tens of gauss or less). We exploit this clear separation between the magnetic field strengths of granule interiors and intergranular magnetic concentrations to better isolate genuine convective granules during the segmentation procedure.

Accordingly, we excluded all pixels with vertical magnetic field strengths exceeding $|B_z| > 300\,\mathrm{G}$ prior to segmentation. This threshold lies well above the field strengths characteristic of granule interiors while remaining well below those of compact intergranular magnetic concentrations, allowing the same criterion to be applied consistently across all three magnetic environments.

Lower thresholds would begin to exclude genuine granule-edge pixels. Conversely, significantly higher thresholds would increasingly retain magnetic bright points and other localized magnetic concentrations within the segmented granules, leading to erroneous watershed merging and consequently an overestimation of granule sizes and other morphological properties. This effect is particularly important in the strong plage simulation because of the higher spatial density of magnetic bright points and associated magnetic upflow features.

\subsubsection{Segmentation and Post-processing}

The binary upflow masks were segmented using a distance-transform-based watershed algorithm, which partitions the domain into discrete, non-overlapping granular cells while preserving realistic boundaries between adjacent upflows. To account for the periodic boundary conditions of the simulation domain, a union-find (disjoint-set) merging step was applied to reconnect granules extending across opposite edges, ensuring that features crossing the domain boundaries were treated as continuous structures.

Following segmentation, small-scale features with an area below 300 pixels (approximately \(0.03~\mathrm{Mm}^2\)) were discarded. This filtering step removes numerical noise and transient, subgranular upflows that do not correspond to fully developed convective cells.

This detection framework, grounded in a physically motivated definition of granules as convective upflows at \(\tau_{500} = 1\), provides a consistent and unbiased basis for comparing convective behavior across different magnetic regimes.

\begin{figure*}[h]
    \centering
    \includegraphics[width=0.95\textwidth]{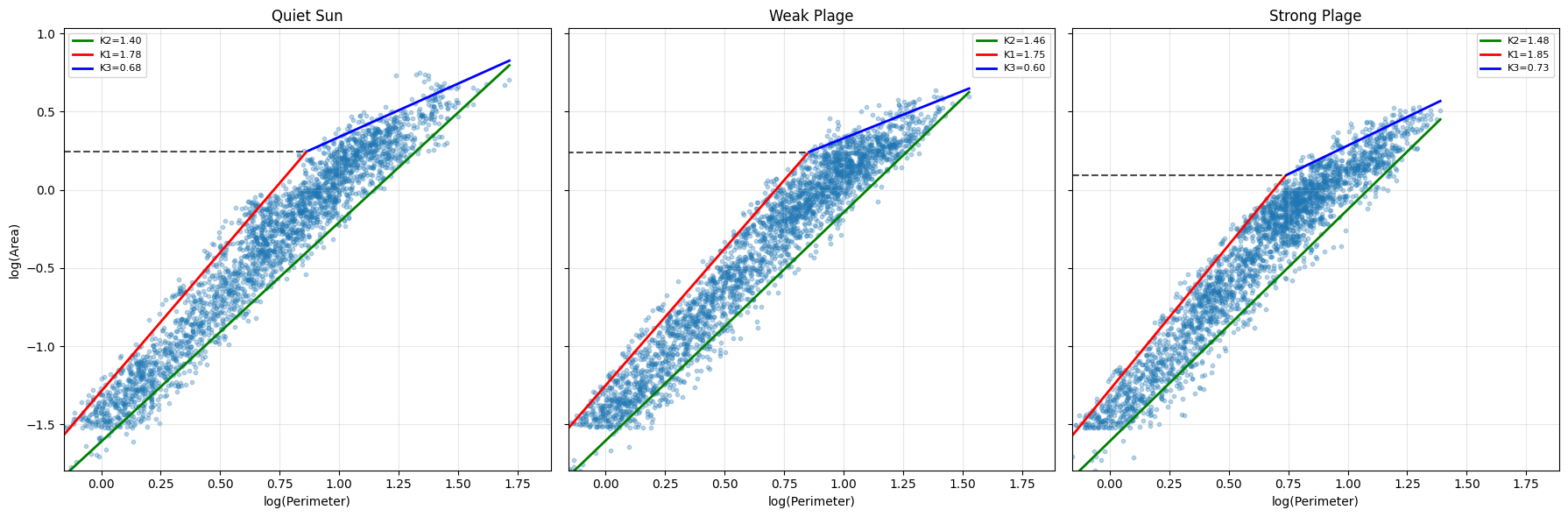}
    \caption{Log–log relationship between granule area and perimeter for three solar regions: QS, WP, and SP. Each panel shows the scatter of individual features (log A vs. log P) after filtering out very small areas (A $>$ 0.01 mm²). Linear regressions  are overplotted, with a breakpoint defined by the intersection of the two upper-envelope fits. The dashed horizontal line marks the corresponding transition area scale. These envelope slopes quantify distinct scaling regimes in the area–perimeter relationship across different magnetic environments.}
    \label{fig:ar_p}
\end{figure*}

\begin{figure*}[h]
    \centering
    \includegraphics[width=0.95\textwidth]{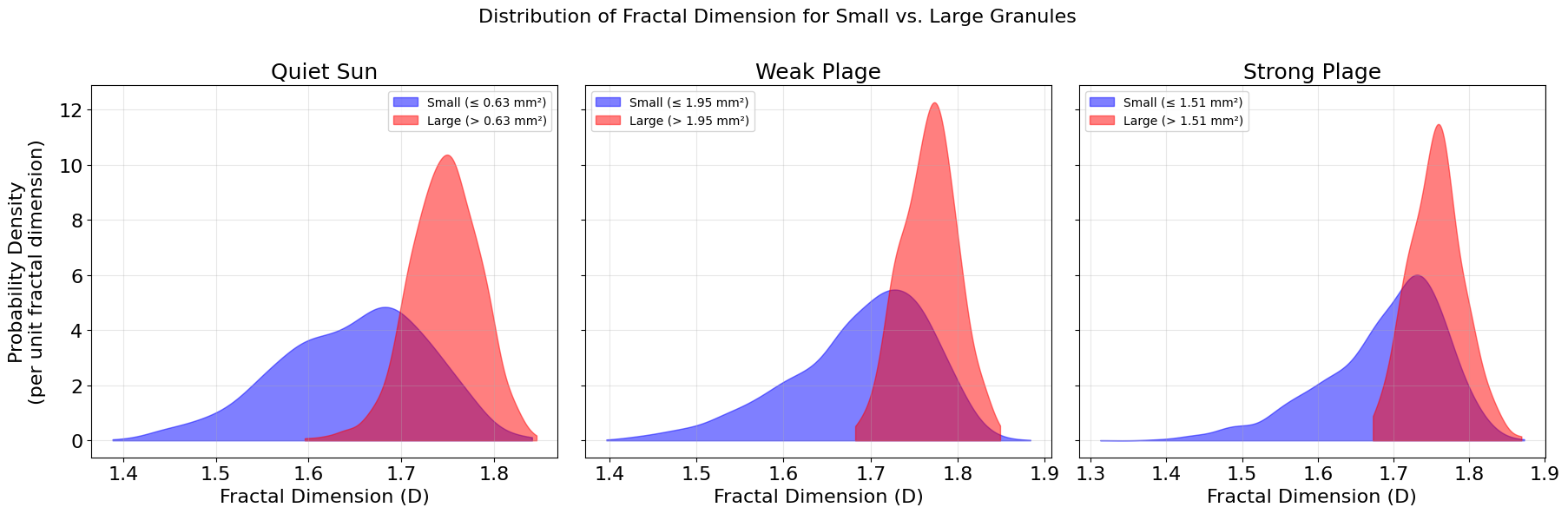}
    \caption{Fractal dimension distributions of small and large granules in different solar regions. Probability density functions (KDE) are shown for QS, WP, and SP, with small and large granules separated by region-specific area thresholds (blue and red shading, respectively).}
    \label{fig:density_fractal}
\end{figure*}

\begin{figure*}[h]
    \centering
    \includegraphics[width=0.95\textwidth]{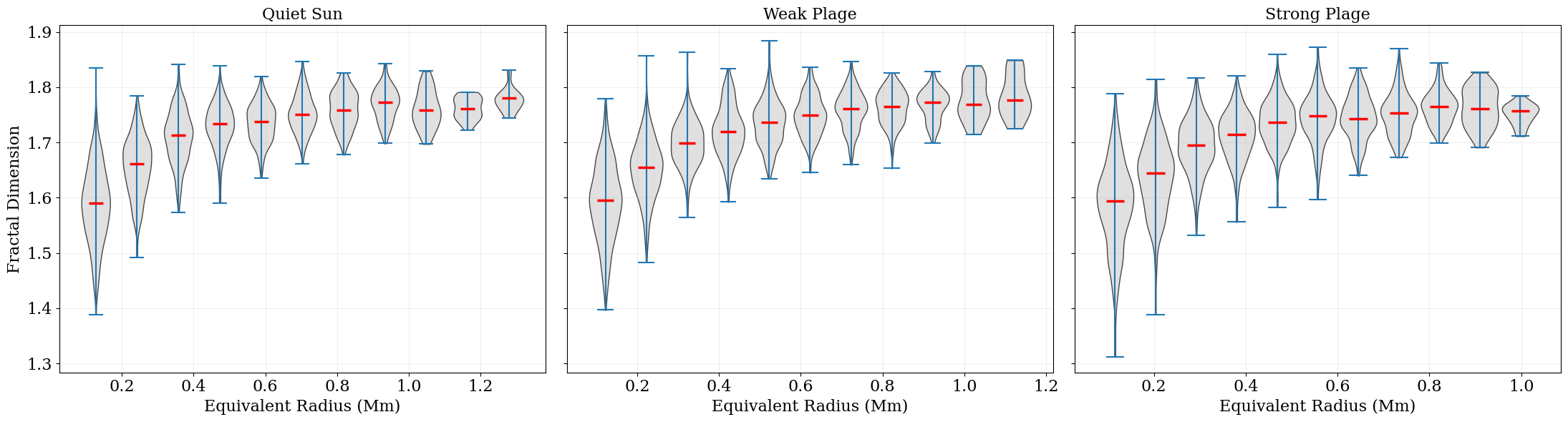}
    \caption{Distribution of fractal dimension as a function of equivalent radius of granules in different solar regions. Violin plots show the distribution of fractal dimension for granules binned by equivalent radius (in Mm) in QS, WP, and SP regions. The red line in each violin represents the median fractal dimension in that bin.
    }
    \label{fig:fd_r}
\end{figure*}

\begin{figure*}[h]
    \centering
    \includegraphics[width=0.95\textwidth]{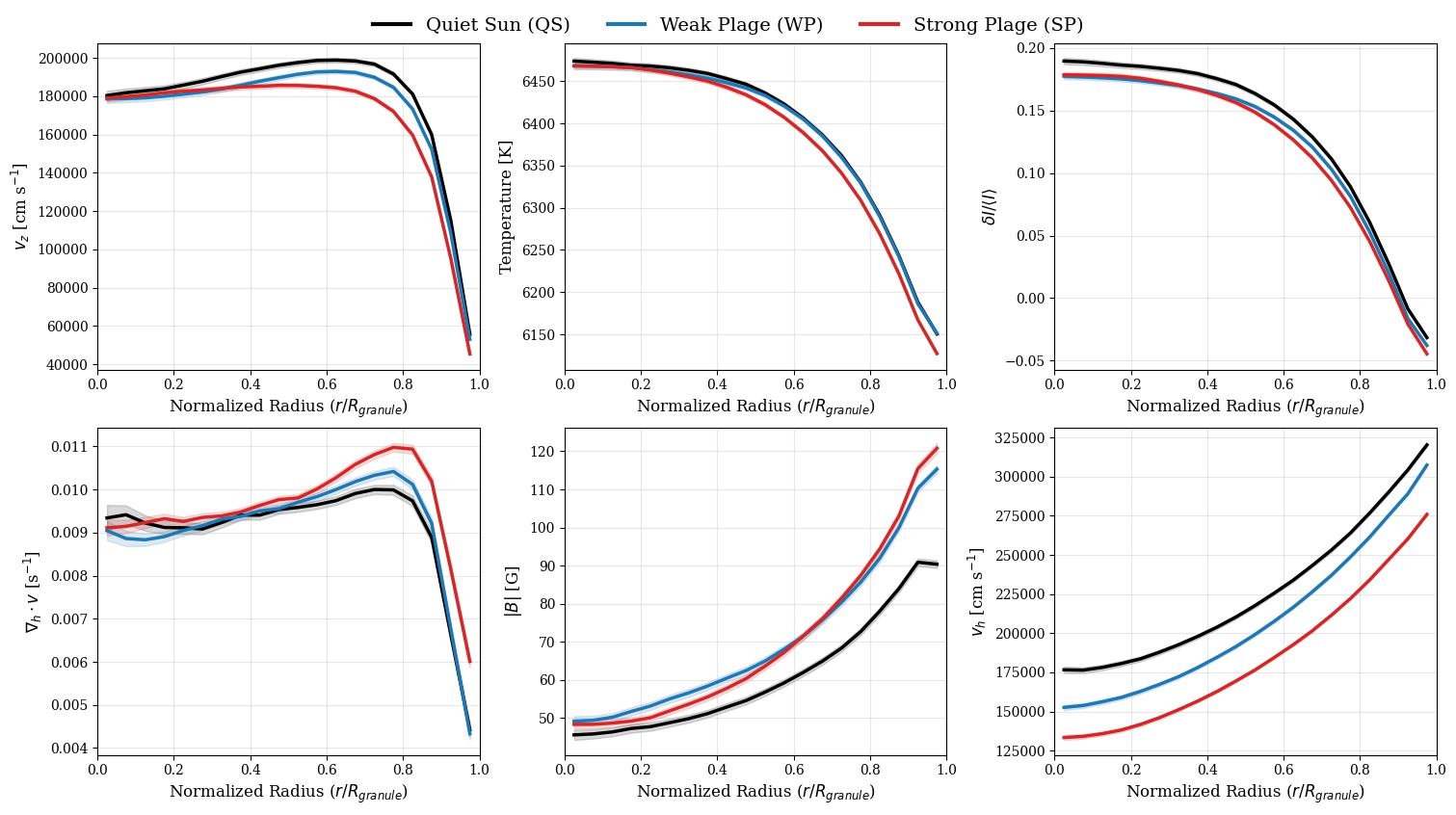}
    \caption{Radial profiles of granulation properties in QS, WP, and SP. Shown are mean values (lines) with standard errors (shaded) of vertical velocity, temperature, intensity contrast, horizontal divergence, magnetic field strength, and horizontal velocity as functions of normalized granule radius.}
    \label{fig:radial_profiles}
\end{figure*}

\begin{figure*}[h]
    \centering
    \includegraphics[width=0.95\textwidth]{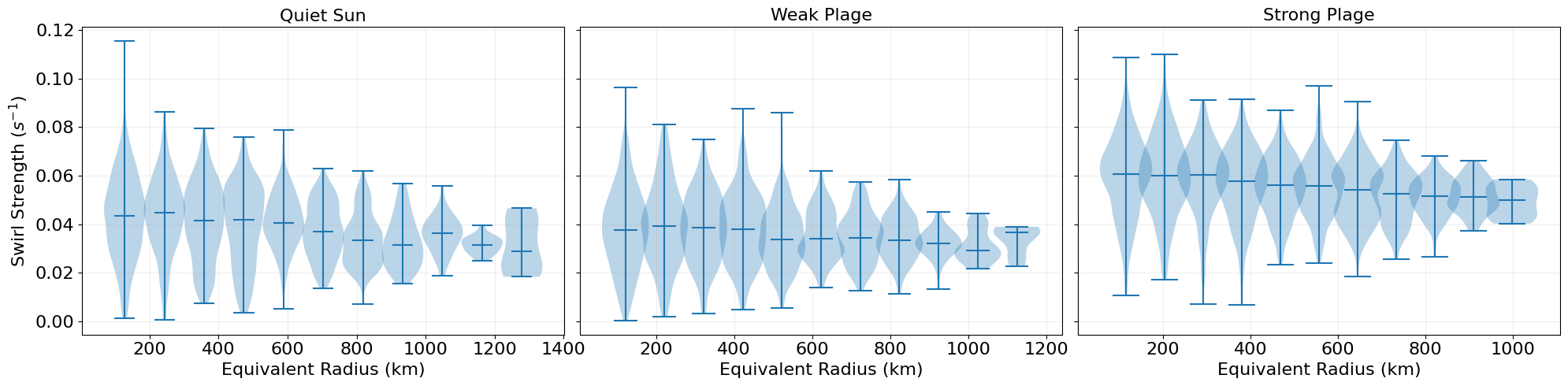}
    \caption{Violin distributions of swirl strength in the intergranular ring as a function of equivalent granule radius for QS, WP, and SP regions. The swirl strength corresponds to the mean value in a 5-pixel ring surrounding each granule, and the equivalent radius is computed from the granule area assuming circular geometry.
    }
    \label{fig:ss_ring}
\end{figure*}

\begin{figure*}[h]
    \centering
    \includegraphics[width=0.95\textwidth]{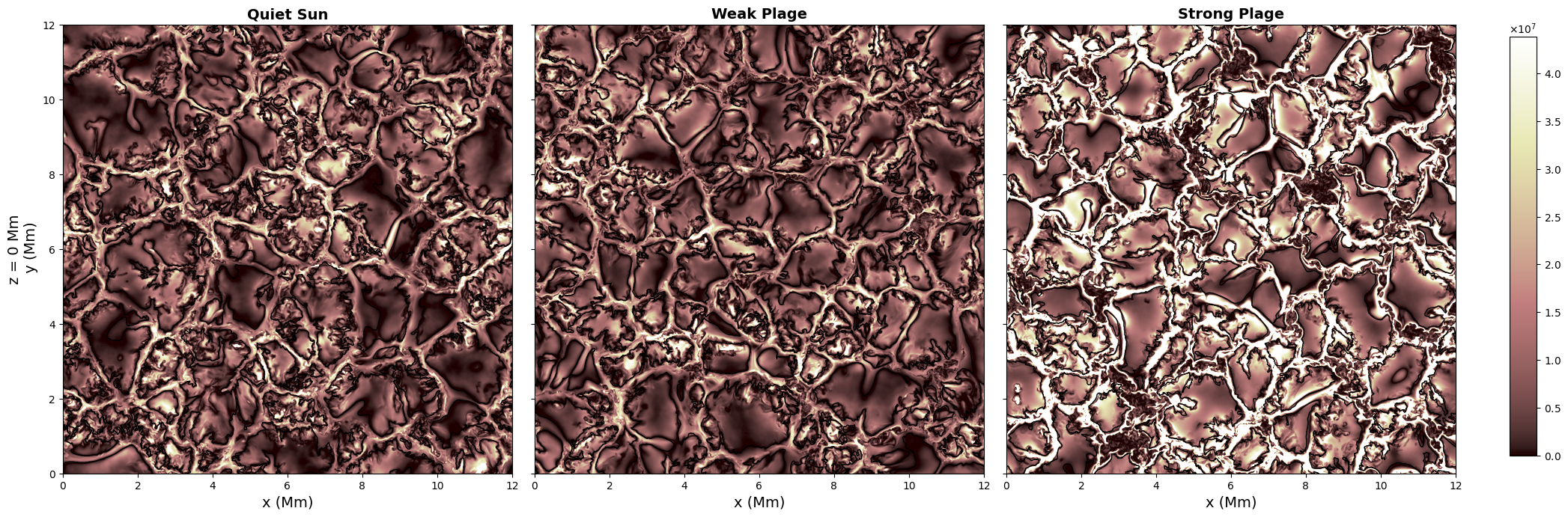}
    \caption{Instantaneous acoustic energy flux across three solar magnetic environments—QS, WP, and SP—at the continuum formation layer ($z = 0$ Mm). Contours denote granule boundaries detected at the continuum formation layer.}
    \label{fig:flux}
\end{figure*}

\begin{figure}[h]
    \centering
    \includegraphics[width=0.45\textwidth]{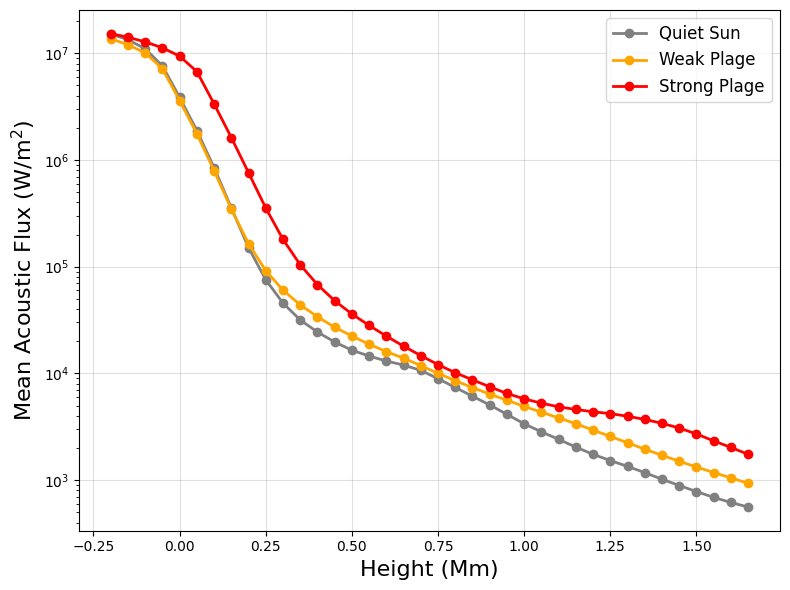}
    \caption{Height dependence of the temporally averaged acoustic energy flux in the QS, WP, and SP regions.
    }
    \label{fig:flux_mean}
\end{figure}

\section{Results}
To investigate how magnetic fields influence photospheric granulation, we compare its statistical, morphological, thermodynamic, flow, vortical, and energetic properties across QS, WP, and SP regions.

Figure \ref{fig:multi_panels} shows the maps of photospheric granulation at optical depth $\tau = 1$ for three magnetic environments: QS (left), WP (middle), and SP (right). The same $12 \times 12~\mathrm{Mm}^2$ region is displayed in each column, enabling a direct spatial comparison as the mean magnetic flux increases. Contours outlining granular boundaries are overlaid in all panels.

The top row presents the vertical velocity $V_z(\tau = 1)$ in km~s$^{-1}$.In all three cases, the velocity field retains the characteristic granular organization, with upflows occupying granule interiors and downflows concentrated in the surrounding intergranular lanes. The spatial pattern remains broadly similar from QS to WP and SP, although the velocity amplitudes and their distributions are modestly modified by the magnetic field. The domain-wide rms vertical velocities are 2.17, 2.25, and 2.10 km~s$^{-1}$ for QS, WP, and SP, respectively, indicating that the magnetic field does not produce strong global suppression of vertical velocity. The upflow component, however, decreases systematically from QS to SP: the mean upflow velocity decreases from 1.60 km~s$^{-1}$ in QS to 1.41 km~s$^{-1}$ in SP,while the corresponding rms velocity decreases from 1.88 to 1.69 km~s$^{-1}$.

The middle row shows the vertical component of the magnetic field, $B_z(\tau = 1)$, in gauss. In the QS, magnetic fields are generally weak and largely restricted to intergranular lanes. In WP, stronger and more organized magnetic patches emerge, often tracing granular boundaries. In the SP regime, intense magnetic concentrations occupy much of the intergranular network and extend into granular interiors, significantly altering the granular pattern. The close spatial association between strong $B_z$ signals and downflow regions underscores the importance of flux concentration and convective collapse in magnetized granulation.
The quiet-Sun has a comparatively small amount of total flux, which is swept by granular flows into isolated, well-separated concentrations at lane intersections and vertices, thus appearing as small, discrete, localized MBP-like points, with much of the lane network remaining largely field-free in between. As the mean flux density increases from quiet Sun to weak plage to strong plage, more flux is available to occupy the same lane network, so individual concentrations grow in cross-sectional area, sit closer together, and increasingly merge into extended, quasi-continuous ribbons of flux that trace out entire lane segments rather than isolated points. In the strong-plage case, the flux is dense enough that most of the intergranular network is at or above the saturation threshold nearly everywhere, giving the visual impression of thick, extensive, continuous flux regions along the lanes, whereas in reality this reflects a higher spatial filling factor of near-equipartition-strength tubes packed side by side, rather than any single tube being more strongly magnetized.

The bottom row displays the continuum intensity normalized to the mean quiet-Sun intensity, $I/\langle I\rangle_{\rm QS}$, allowing direct comparison across the three magnetic-field regimes. The QS case exhibits pronounced contrast between bright granules and dark intergranular lanes. With increasing magnetic field strength, the granulation becomes progressively smaller and more irregular, while bright magnetic elements become increasingly visible along the intergranular lanes. The domain-wide rms intensity contrast decreases from 15.94\% in QS to 15.79\% in WP and 15.64\% in SP, indicating a modest reduction in spatial intensity fluctuations. This trend is consistent with the modification and partial suppression of convective motions by the Lorentz force in magnetized regions and agrees with observations of solar plage at disk centre, which report reduced granulation contrast and altered granular morphology.

Despite this reduction in contrast, the domain-averaged continuum intensity remains approximately unchanged, with $\langle I\rangle_{\rm WP}/\langle I\rangle_{\rm QS}=1.013$ and $\langle I\rangle_{\rm SP}/\langle I\rangle_{\rm QS}=1.014$. The small enhancement of the mean intensity ($\sim 1.3$--$1.4\%$) may reflect changes in the thermodynamic and opacity structure associated with magnetic concentrations, including bright magnetic elements such as MBPs, which may alter the location of the $\tau=1$ surface and allow deeper, hotter layers to contribute to the emergent intensity. However, the contribution of these localized magnetic elements to the domain-averaged intensity is not quantified separately here.

On the whole, the figure illustrates a clear and systematic evolution of granulation properties from QS to SP. Granular sizes and intensity contrasts decrease, vertical convective velocities are reduced, and the magnetic filling factor increases. The overlaid granular contours highlight how magnetic fields reshape both the morphology and dynamics of individual granules, providing direct visual evidence of magneto-convective processes in the photosphere.

Figure~\ref{fig:area_contribution} illustrates the fractional surface-area contribution of granules as a function of their diameter, shown in three panels corresponding to the QS, WP, and SP. In all magnetic environments, the dominant convective scale peaks in the range of 1–1.5~Mm, consistent with values reported from high-resolution observations and numerical simulations \citep{Stein1998,Buehler2015}. This persistence indicates that, although increasing magnetic flux density reduces the mean granule size \citep{Falco2017}, it does not substantially modify the fundamental convective length scale set by radiative cooling and stratification. Instead, magnetic fields primarily redistribute the surface area among granules: the contribution from large granules is suppressed, as seen in the diminished broad-diameter tail of the distributions, while the relative area contribution of smaller granules increases, particularly in plage regions.

The redistribution of area across granule sizes is also reflected in the probability distributions of individual granule diameters (Figure~\ref{fig:pdf_vs_r}). Across all magnetic environments, the two-regime pattern, a power-law tail for small diameters and a Gaussian core for large ones, persists, consistent with earlier observations \citep{Hirzberger1997,Liu2021}. In magnetized regions, the power-law slope becomes shallower and the Gaussian width narrows, signifying magnetic suppression of small-scale fragmentation and reduced variability among larger granules \citep{Buehler2015,Falco2017}. 

The power-law fits weaken near the transition scale, particularly in WP and SP, implying that the intermediate population of mixed convective–turbulent granules characteristic of the QS is compressed into the turbulent regime under magnetic confinement. Thus, magnetized regions exhibit a blended or weakened small-scale power-law regime rather than a distinct second transition domain, consistent with the magnetic damping of intermediate convective structures reported by \citep{Liu2021}.

The precise position of the power-law–Gaussian split varies non-monotonically with magnetic field strength. These variations reflect changes in the relative populations of small and large granules, while the dominant convective length scale remains primarily governed by radiative cooling and atmospheric stratification rather than by the magnetic field strengths considered in this study.

We attribute this non-monotonic behavior to the competing effects of intergranular lane widening and magnetic suppression. Photospheric magnetic fields are advected by convective and turbulent motions, accumulating in the dense intergranular lanes. In magnetized regions, the concentration of magnetic flux dynamically widens these lanes relative to the QS.

The power-law regime of the size distribution is dominated by small, fragmented granules residing within this intergranular network. In the QS, the narrow lanes strictly limit the maximum size these turbulent fragments can achieve before interacting with primary convective cells, resulting in a transition scale (breakpoint) at smaller diameters. In the WP regime, the magnetically expanded network provides these fragmented granules with more space to grow, pushing the transition breakpoint to larger diameters.

In the SP regime, although the intergranular lanes remain wide, the substantially stronger magnetic field increasingly influences convective motions, limiting the growth and survival of larger granules associated with the power-law component. Consequently, the transition diameter decreases again, producing a non-monotonic variation with the largest breakpoint occurring in the WP regime.

We next examine whether the changes in granule-size distributions are accompanied by systematic changes in granule shape, as characterized by the eccentricity distributions shown in Figure~\ref{fig:ecce}. The mean and median eccentricities ($\approx 0.80$--$0.83$) remain nearly constant among QS, WP, and SP, in line with previous studies showing that magnetic fields exert only modest control on granule elongation \citep{Buehler2015,Danilovic2010}. However, a slight increase in the proportion of low-eccentricity (rounder) granules in plage regions suggests marginally more circular shapes under magnetic tension. Vertical magnetic stress reduces horizontal shear and lateral spreading \citep{Falco2017}, producing smaller, more regular cells. This geometric stabilization confirms that magnetism constrains convective morphology without disturbing the radiative–convective equilibrium setting the granulation size \citep{Stein1998,Beeck2013}.

Beyond these morphological changes, magnetic fields may also modify the thermodynamic and kinematic properties of individual granules. Figure~\ref{fig:vz_T} shows the relationship between the mean granule temperature and mean upflow velocity in the three magnetic environments
. A strong positive correlation between mean (averaged over granule) temperature and mean upflow velocity exists in all environments, indicating that buoyancy remains the primary driver of convection even under strong magnetic influence. To further elucidate this relationship, granules are divided into two populations. Group 1 consists of large granules with diameters exceeding the cutoff scale that separates the power-law and Gaussian regimes of the size distribution, while Group 2 includes granules smaller than this cutoff. Large granules occupy a compact phase-space region characterized by high temperature and strong upflows, whereas small granules display a broader spread, reflecting their more intermittent and heterogeneous nature. 

With increasing magnetic flux, both populations converge toward intermediate values: large granules exhibit reduced temperatures and velocities, while small granules show a slight temperature increase owing to inhibited horizontal expansion and reduced adiabatic cooling.

To quantify how magnetic fields affect the geometric and dynamical complexity of the granulation pattern, we examined the perimeter--area scaling and the associated local box-counting fractal dimension ($D_f$) (Figures~\ref{fig:ar_p}–\ref{fig:fd_r}). The box-counting fractal dimension is formally defined as
$D_f=\lim_{\epsilon\rightarrow0}\frac{\log N(\epsilon)}{\log(1/\epsilon)},$
where $N(\epsilon)$ is the number of square boxes of side length $\epsilon$ required to cover the segmented granule. In practice, $D_f$ is obtained as the slope of a least-squares fit to $\log N(\epsilon)$ versus $\log(1/\epsilon)$ over a range of box sizes. Values of $D_f$ approaching 2 correspond to compact, space-filling granules, whereas smaller values indicate increasingly irregular or fragmented morphologies.

In all cases, the perimeter–area relation follows the empirical scaling law $P \propto A^{D/2}$ \citep{Roudier1986}, indicating self-similar behavior. Two distinct scaling regimes are evident, corresponding to small and large granules, consistent with earlier observational studies \citep{Hirzberger1997}. The measured slopes—and hence the effective fractal dimensions—are remarkably similar in QS, WP, and SP regions. This invariance implies that the underlying turbulent scaling of photospheric convection is universal and largely insensitive to magnetic field strength \citep{Abramenko2012}. However, the characteristic transition between the two regimes shifts systematically toward smaller spatial scales from QS to SP. This shift indicates that increasing magnetic pressure restricts horizontal expansion and enhances fragmentation of convective cells, in agreement with previous high-resolution radiative MHD simulations \citep{SanchezCuberes2002,Vogler2005,Beeck2013}.

The corresponding distributions of local fractal dimension (Figure~\ref{fig:density_fractal}) reinforce this dual influence. Fractal dimension quantifies how ``irregular” or convoluted the granule boundaries become, reflecting turbulence and complexity of the plasma structures. Larger granules with stronger horizontal flows and interaction with turbulent intergranular lanes tend to have higher fractal dimensions, reflecting enhanced turbulent shearing and flow instabilities there.  Large granules in magnetized regions exhibit narrower, lower-variance $D_f$ distributions, reflecting geometric standardization due to magnetic stabilization. Conversely, small granules display higher and broader $D_f$ values, indicative of roughened boundaries and enhanced shear in intergranular lanes \citep{Falco2017,Beeck2013}. The dependence of $D_f$ on granule size (Figure~\ref{fig:fd_r}) reveals a steady increase toward an asymptotic value of $\approx 1.8$, beyond which further growth leads to fragmentation rather than additional irregularity \citep{Rast2003}. At smaller scales, turbulence
creates self-similar fractal-like structures. At larger scales, interactions among granules and turbulent stresses increase boundary irregularity and complexity, increasing fractal dimension. Smaller granules have lower fractal dimensions, so their perimeter grows less rapidly with area. Larger granules show higher fractal dimensions, showing more complex and convoluted boundaries that fill the space more. Magnetized regions exhibit slightly higher $D_f$ for small granules and lower variance for large ones, confirming that magnetism roughens small scales while stabilizing large structures \citep{Buehler2015}.

Building on these geometric and fractal results, we examined the radial organization of flow fields (Figure~\ref{fig:radial_profiles}). All magnetic environments show hot, upflowing interiors that diverge horizontally and cool rapidly at their edges, consistent with surface-driven convection. As magnetic flux increases, the amplitudes of velocity, temperature excess, and intensity contrast all decrease, yet their normalized radial profiles remain nearly identical. Magnetic fields therefore scale down convective intensity without altering the fundamental overturning geometry, rescaling efficiency rather than structure.
Furthermore, the horizontal divergence peaks near the granule boundary in all regions, with slightly higher values in magnetized environments, indicating enhanced shear and compression at magnetic interfaces. The mean magnetic field strength rises steadily with radius, reflecting the accumulation of flux along intergranular lanes, while the horizontal velocity increases outward and reaches its maximum near the edges, where divergent outflows transition into intergranular downflows. Together, these trends illustrate that magnetism modifies the amplitude and spatial distribution of granular flows without changing their overall organization.


The interplay between suppression and stabilization becomes most evident in the behavior of intergranular vortices (Figure~\ref{fig:ss_ring}). Swirl magnitude peaks at small scales where granules interact within high-shear downflow vertices. With increasing magnetic flux, the strength and coherence of these vortices rise systematically, reaching their maxima in SP. Magnetic tension stabilizes rotating flows by anchoring them to flux concentrations, allowing them to persist against turbulent disruption \citep{Shelyag2011,Wedemeyer2012}. Observations by \citet{2020ApJ...894L..17Y,2021A&A...645A...3Y} corroborate the ubiquity of such anchored vortices in plage regions, where magnetic fields enhance both coherence and longevity. Larger, smoother granules exhibit weaker peripheral swirls, reinforcing the inverse relation between granule stability and local vorticity generation.

Finally, to connect surface convection to atmospheric energy transport, we evaluated the spatial and vertical distributions of acoustic flux (Figures~\ref{fig:flux}--\ref{fig:flux_mean}) estimated following \cite{2009A&A...508..941B} as 
$F_{\rm ac}=\rho_0\left\langle {v_z'}^{\,2}\right\rangle c_s$,
where $v_z'=v_z-\langle v_z\rangle_t$ is the fluctuating vertical velocity about its temporal mean, $\rho_0$ is the temporally averaged density, and
$c_s=(\gamma p_0/\rho_0)^{1/2}$
is the corresponding sound speed with $\gamma=5/3$.
Acoustic emission concentrates along intergranular lanes and granule boundaries, zones of sharp vertical velocity gradients and compressive downflows, consistent with previous findings \citep{Stein1998,Nordlund2009}. Bright filamentary patterns trace shear interfaces, and localized high-flux patches mark transient upflow shocks from overshooting plumes \citep{Rast2003, Carlsson1997}. From QS to SP, acoustic flux intensifies and becomes more spatially organized, forming bright, continuous networks coincident with magnetic lanes. The mean vertical flux decreases exponentially with height due to radiative damping and shock dissipation, with a break near $z \approx 0.3$~Mm marking the transition from convective to propagating shocks. Across all heights, SP $>$ WP $>$ QS, indicating more efficient acoustic generation in magnetic regions. The persistence of this ordering up to $z \approx 1.5$~Mm shows that magnetically generated acoustic energy is transmitted upward efficiently. The nearly parallel decay slopes above $z > 0.75$~Mm imply comparable damping rates, confirming that magnetic fields boost generation rather than modify propagation. Near the surface ($z \lesssim 0.1$~Mm), the acoustic flux in SP reaches $\sim10^7$~W~m$^{-2}$, several times that of QS, likely arising from magneto-acoustic coupling within flux tubes where convective motions excite longitudinal waves \citep{Vigeesh2009,2021A&A...645A...3Y}.

\section{Discussion and Conclusions}

The results indicate that, within the quiet-Sun and plage regimes investigated here, magnetic fields strongly influence the morphology and dynamics of photospheric convection without producing a substantial change in the characteristic granulation scale. The persistence of a granulation scale of $\sim 1.5\,\mathrm{Mm}$ across quiet-Sun and plage regions suggests that, within the plage magnetic environments considered here, the dominant convective length scale remains primarily governed by radiative cooling and atmospheric stratification. Plage magnetic fields appear to regulate the surface manifestation of convection by redistributing energy among different structural modes and modifying the relative abundance of granular populations, whereas the substantially stronger and more spatially pervasive magnetic fields characteristic of mature active regions and sunspot umbrae are known to suppress and reorganize convective transport, giving rise to highly constrained magnetoconvective structures such as umbral dots and penumbral filaments \citep{Schuessler2006,Borrero2011}.

This regulatory influence acts mainly through horizontal confinement. As magnetic pressure increases, large granules are truncated, and small ones become more common, redistributing surface area among granules while preserving the two-regime size distribution, despite shifts in the relative contributions of each regime. Magnetic fields suppress the horizontal expansion of large granules while maintaining small-scale turbulence in intergranular lanes. This confinement also explains the slightly rounder shapes of granules in magnetized regions, since vertical magnetic tension reduces shear and lateral spreading without disturbing the radiative–convective balance that sets the characteristic granulation scale.

The thermodynamic and kinematic properties of convection reveal a similar modulation rather than transformation: while the positive correlation between temperature and vertical velocity is maintained across all magnetic environments, the amplitude of this coupling changes. This persistent correlation indicates that buoyancy remains the central driver of convective motion. Magnetic tension suppresses buoyant acceleration, resulting in cooler, slower large granules, while magnetic confinement limits adiabatic cooling in smaller ones, yielding slightly higher retained temperatures and a compressed dynamic range, with reduced contrasts between granule populations. This amplitude rescaling aligns with MHD simulations showing that magnetic forces redistribute energy between vertical and horizontal flows while leaving the overturning pattern intact.

The response of the mean continuum intensity to magnetic field strength is more complex than that of the intensity contrast alone. The domain-averaged intensity reflects the combined contributions of magnetically modified convective transport, localized bright magnetic structures, and their respective filling factors within the region of interest. Observational and numerical studies have reported a weak enhancement of continuum intensity at intermediate magnetic flux densities, followed by a decrease at stronger fields [add relevant citations]. This suggests that the mean intensity may initially increase as magnetic concentrations modify the atmospheric thermodynamic structure and the formation height of the continuum, but eventually decrease when increasingly large and coherent magnetic structures, such as pores and sunspots, suppress convection over a substantial fraction of the surface. The resulting mean intensity, therefore, represents the net radiative response of the magnetized atmosphere rather than a direct measure of the efficiency of convective energy transport alone.

The structural complexity of the granular field likewise reflects a magnetically modulated but fundamentally universal turbulent cascade. The invariant perimeter–area scaling across magnetic regimes indicates that the turbulent self-similarity of convection endures despite magnetic confinement. However, the transition between compact and fragmented scaling shifts toward smaller sizes as field strength increases, demonstrating that magnetic pressure limits granule growth and promotes the formation of smaller, short-lived cells. Large granules thus become geometrically standardized, while smaller ones develop rougher, more irregular boundaries driven by enhanced shear in magnetized intergranular lanes. This dual behavior, suppression of large-scale irregularity and amplification of fine-scale roughness, illustrates how magnetism compresses the morphological diversity of convection. The fractal dimension approaching an asymptotic value near 1.8 marks the threshold at which further expansion leads to fragmentation rather than additional irregularity.

This interplay of suppression and confinement naturally extends to the dynamics of intergranular vortices. Magnetic tension stabilizes rotational motions by anchoring them to flux concentrations, transforming transient eddies into coherent, long-lived vortices. These persistent structures redirect part of the convective kinetic energy into organized rotational modes, effectively shifting the convective energy spectrum toward stable, magnetically supported flows. This behavior is consistent with observations of magnetically anchored vortices in plage regions \citep{Shelyag2011,2021A&A...645A...3Y}.

The enhanced acoustic energy flux in magnetized regions is co-located with elevated vorticity, suggesting that strong vortices and shear interfaces act as acoustic sources by converting rotational and compressive motions into upward-propagating waves. While the acoustic flux decays exponentially with height due to radiative damping and shock dissipation, the consistently higher fluxes in magnetized regions imply that magnetic structuring enhances wave-generation efficiency. Near the surface, flux levels approaching $10^7$~W~m$^{-2}$ in SP indicate that magneto-acoustic coupling within flux tubes contributes significantly to chromospheric energy input, even if not sufficient on its own to meet heating demands.

Together, these results present a coherent picture of magnetoconvective regulation. Magnetic fields reorganize the system’s energy and geometry by constraining large-scale expansion, stabilizing cellular boundaries, and sustaining fine-scale turbulence and vorticity, thereby channeling convective energy into structured, long-lived, and acoustically active modes. The photosphere thus emerges as a self-organizing system where magnetic confinement transforms chaotic convection into a coordinated, multi-scale energy network linking the solar surface to its atmosphere.

\section*{Acknowledgements}
N.Y. acknowledges the support from the DST INSPIRE Faculty Grant (IF21-PH-268) and the SERB MATRICS grant (MTR/2023/001332).
\bibliography{solar_bibliography_revised}{}
\bibliographystyle{apj}

\end{document}